\documentclass[conference]{IEEEtran}
\IEEEoverridecommandlockouts

\usepackage{cite}
\usepackage{amsmath,amssymb,amsfonts}
\usepackage{algorithmic}
\usepackage{graphicx}
\usepackage{textcomp}
\usepackage{xcolor}
\usepackage{balance}
\usepackage{booktabs}   
\usepackage{microtype}
\usepackage{url}
\usepackage{subcaption}
\usepackage{multirow}
\usepackage{makecell}
\usepackage{enumitem}
\usepackage{tikz}
\usepackage{xparse}
\usetikzlibrary{shapes.geometric, arrows, positioning}
\usepackage[most]{tcolorbox}

\def\BibTeX{{\rm B\kern-.05em{\sc i\kern-.025em b}\kern-.08em
    T\kern-.1667em\lower.7ex\hbox{E}\kern-.125emX}}

\tcbset{textmarker/.style={enhanced, parbox=true, breakable, boxrule=0mm, boxsep=0.5mm, arc=0mm,
outer arc=0mm, left=1mm, right=0mm, top=0mm, bottom=0mm, toptitle=1mm,
bottomtitle=1mm, oversize, frame hidden}}
\newtcolorbox{promptBox}{textmarker, borderline west={1pt}{0pt}{black}, colback=black!5!white}
\newtcolorbox{takeawaysBox}{textmarker, borderline west={1pt}{0pt}{blue}, colback=black!0!white}
\newtcolorbox{limitationBox}{textmarker, borderline west={1pt}{0pt}{red}, colback=black!0!white}

\ExplSyntaxOn
\NewDocumentCommand{\takeaways}{m}
{
  \begin{takeawaysBox}
  \textbf{Takeaways.}
  \tl_if_in:nnTF {#1} {\item}
    {
      \begin{enumerate}[label=(\roman*), leftmargin=*, align=left]
      #1
      \end{enumerate}
    }
    {
      #1
    }
  \end{takeawaysBox}
}
\ExplSyntaxOff

\begin{document}

\title{SPiDER: A Hop-by-Hop Secure and Privacy-Preserving DNS Extension}

\author{\IEEEauthorblockN{Shreya Roy, Aditya Kulkarni, and Tamal Das}
\IEEEauthorblockA{\emph{Indian Institute of Technology Dharwad, India} \\
\{shreya.roy, aditya.kulkarni, tamal\}@iitdh.ac.in}
}

\maketitle

\begin{abstract}
The traditional Domain Name System (DNS) resolves queries in plaintext over UDP port~53, making it vulnerable to eavesdropping and tampering. DNS-over-TLS (DoT), DNS-over-HTTPS (DoH), and DNS-over-QUIC (DoQ) encrypt the client-to-resolver traffic; DNSSEC authenticates DNS data, and RFC~9539 protects resolver-to-nameserver traffic. However, each protocol protects only a single hop, and RFC~9539 does so only opportunistically, without authentication, leaving queries exposed. Full-DoH covers every hop, but requires a TLS session and certificate validation per authoritative server, which increases resolution time by 2.4--2.7$\times$. To provide authenticated encryption at every hop without requiring a per-hop TLS handshake, we propose SPiDER, Secure and Private DNS with Encrypted Resolution, which protects each hop: from the local resolver, through the recursive resolver, to the authoritative nameserver, using handshake-free, per-message asymmetric cryptography. Every message is signed with RSA-PSS and encrypted with RSA-OAEP. Each SPiDER message is carried in a fixed 516-byte ciphertext, and our experiments show that SPiDER's RTT lies between that of DoT and DoH for SPiDER-agnostic domains, with a higher RTT for SPiDER-compliant domains.
\end{abstract}


\section{Introduction}
\label{sec:Introduction}
\begin{figure}[th]
    \centering
    \includegraphics[scale=0.25]{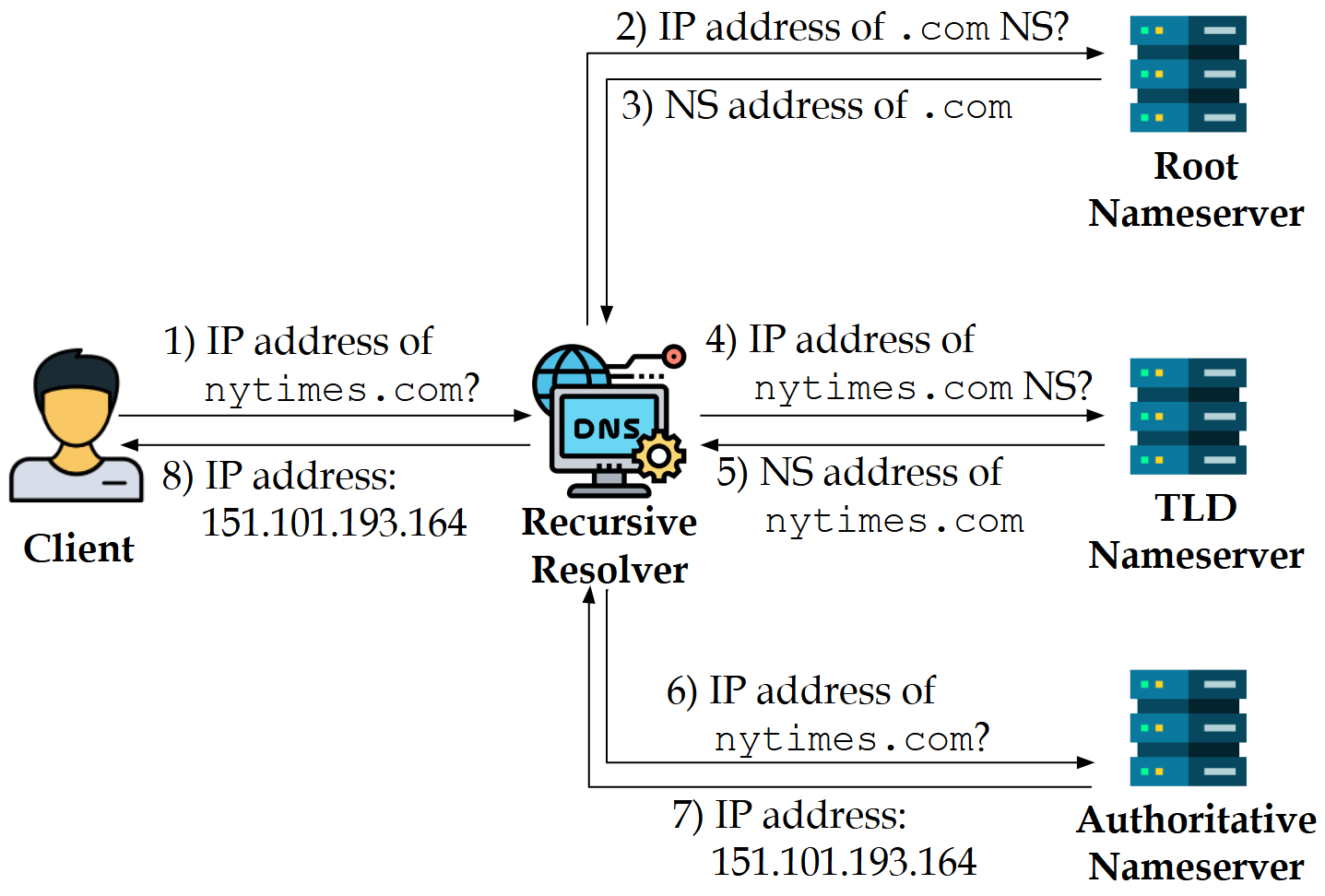}
    \caption{DNS Hierarchy}
    \label{fig:DNS_Hierarchy}
\end{figure}

The Domain Name System (DNS)~\cite{RFC_1034} translates human-readable domain names (e.g., \texttt{nytimes.com}) into IP addresses (e.g., 151.101.193.164), and so often referred to as the ``phonebook of the Internet''. It mainly operates over UDP on port~53 and is therefore referred to as Do53. Figure~\ref{fig:DNS_Hierarchy} shows the resolution process with three primary entities: the client, the recursive resolver (RR), and the nameservers. The client initiates a DNS query and forwards it to the RR. Considering the resolver's cache does not contain the response to the received query, it communicates sequentially with the root, the top-level domain (TLD), and the authoritative nameserver (ANS) of the queried domain to obtain a response. On receiving the response, the RR caches and forwards it to the client. The traditional Do53 protocol lacks inherent cryptographic protection, as it transmits DNS queries and responses in plaintext. This makes DNS vulnerable because it lacks integrity and authentication mechanisms.

Over the years, large-scale incidents such as the Spamhaus attack~\cite{Spamhaus_Attack} and the Mirai botnet attack~\cite{Mirai_Dyn_Attack} have demonstrated how DNS infrastructure can be exploited at scale, leading to widespread service disruption. Beyond availability concerns, DNS also introduces significant privacy and security risks, as plaintext DNS traffic enables pervasive monitoring and message manipulation, especially over untrusted networks. Recognizing this, the IETF in RFC~9076 emphasized the need to address DNS privacy vulnerabilities across the resolution process.

Since then, the IETF has standardized several protocols that address issues with the traditional Do53 approach and secure the DNS resolution process. \textit{DNS-over-TLS (DoT)}~\cite{DoT_RFC}, \textit{DNS-over-HTTPS (DoH)}~\cite{DoH_RFC}, and \textit{DNS-over-QUIC (DoQ)}~\cite{DoQ_RFC} encrypt the DNS queries in the client-to-resolver hop. DoT and DoH use TCP+TLS handshakes, whereas DoQ relies on the QUIC~\cite{rfc9000} protocol, which overcomes the head-of-line blocking problem in TCP and provides 0-RTT resumption. On the resolver-to-nameserver hop, \textit{Domain Name System Security Extensions (DNSSEC)}~\cite{RFC_4034, RFC_4035} ensures message integrity and nameservers' authenticity. RFC~9539~\cite{RFC_9539} opportunistically encrypts the resolver-to-nameserver hop against passive eavesdroppers. While these standards significantly strengthen DNS security, each operates on a single hop: either the client-to-resolver or the resolver-to-nameserver. Full-DoH~\cite{full-DoH} protects every hop by carrying all lookups over HTTPS, at the cost of a TLS session and certificate validation per authoritative server.

This motivates \textit{SPiDER}: \textit{Secure and Private DNS with Encrypted Resolution}, a hop-by-hop encrypted DNS resolution protocol that ensures confidentiality and authentication on every hop from the LR to the ANS. SPiDER introduces a double-layer asymmetric cryptography mechanism to protect DNS queries at each stage of the resolution process. Thereafter, we evaluate its performance in terms of computational and communication overhead, and compare it with the IETF-standardized DNS protocols. We also release our codebase publicly on GitHub~\cite{SPiDER_Codebase}.

The rest of this paper is structured as follows: Section~\ref{sec:Related_Work} discusses related DNS protocols. Section~\ref{sec:Methodology} presents the SPiDER protocol. Section~\ref{sec:Resolution_Architecture_and_System_Configuration} details the system architecture and configuration required for SPiDER deployment. Section~\ref{sec:Performance_Evaluation} presents the comparisons with existing secure DNS protocols and performance evaluation of SPiDER. Finally, Section~\ref{sec:Conclusion} presents the concluding remarks with future directions.

\section{Related Work}
\label{sec:Related_Work}
In this section, we describe DNS protocols that achieve one or more of the following objectives: (i) ensure DNS query confidentiality between the client and the RR, (ii) enhance security by adding authentication and data integrity to DNS queries between RRs and the nameservers, or (iii) preserve client's privacy by introducing an intermediary between the client and the RR.

\subsection{Client-to-Resolver Hop}
The traditional Do53 protocol transmits DNS queries in plaintext over UDP port~53, exposing them to eavesdropping and tampering. To address this, DoT~\cite{DoT_RFC} and DoH~\cite{DoH_RFC} encrypt DNS queries between the client and the RR using TCP and TLS handshakes that generate session keys to secure DNS traffic. While DoT operates on port~853 and is susceptible to blocking, DoH uses port~443, allowing it to blend with regular web traffic. However, both DoT and DoH rely on TCP and suffer from head-of-line blocking; the QUIC transport protocol~\cite{rfc9000} mitigates these issues through multiplexing and 0-RTT session resumption, and DoQ~\cite{DoQ_RFC} builds upon QUIC to provide secure and efficient DNS query resolution. DNSCrypt~\cite{DNSCrypt} uses a different approach by applying per-packet authenticated encryption to the client-to-resolver hop.

\subsection{Resolver-to-Nameserver Hop}
DNSSEC~\cite{RFC_4034,RFC_4035} provides authenticity and integrity of DNS responses by digitally signing DNS records. However, DNSSEC does not provide confidentiality, leaving DNS queries and responses visible to eavesdroppers. QNAME minimization~\cite{QNAME_RFC} further improves privacy by minimizing the amount of information sent from the RR to the nameservers. Instead of sending the entire QNAME, it sends the closest ancestor of the full QNAME. TSIG~\cite{RFC_8945} and SIG(0)~\cite{RFC_2931} authenticate individual DNS transactions using shared secrets and public keys, respectively, but do not encrypt them. DNSCurve~\cite{DNSCurve} encrypts and authenticates resolver-to-authoritative packets using elliptic curve cryptography, with the server's public key embedded in its \texttt{NS} name.

\subsection{Privacy-Preserving Extensions: Oblivious DNS Protocols}
Although DoT, DoH, and DoQ encrypt DNS queries between the client and the RR, the client's identity (IP address and queried domain name) remains visible to the resolver, enabling potential profiling. To mitigate this, privacy-preserving \textit{oblivious} protocols such as Oblivious DNS (ODNS)~\cite{schmitt2018oblivious}, Oblivious DoH (ODoH)~\cite{ODoH_RFC}, and Oblivious DoQ (ODoQ)~\cite{ODoQ_Protocol} introduce an intermediary proxy that hides the client's identity from the RR, while the query is encrypted with the RR's public key, preventing the proxy from profiling the client. However, these approaches protect only the client-to-resolver hop of the resolution path; queries forwarded by RR to ANS remain unencrypted.

\subsection{Encrypted Recursive-to-Authoritative Communication}
RFC~9539~\cite{RFC_9539} is an experimental protocol that extends encrypted transport to the resolver-to-nameserver hop. In this protocol, the RR probes the ANS for DoT or DoQ support without any prior coordination, and uses the encrypted transport whenever the ANS supports it. DoH is not considered because the RR cannot discover the DoH URL path on its own. The RR records which encrypted transports have recently worked for an ANS IP address, reuses sessions via resumption tickets, and falls back to Do53 when encryption fails. The RFC defends only against passive observers, as servers are not authenticated.

\subsection{Full-Path Encryption: Full-DoH}
Full-DoH~\cite{full-DoH} extends DoH across the entire DNS resolution path so that all recursive lookups to root, TLD, and ANS are carried over HTTPS and protected using TLS. This approach enhances privacy by preventing analysis of authoritative DNS logs. However, it requires establishing HTTPS/TLS sessions and performing certificate validation for every resolver-to-authoritative query, resulting in additional latency and operational overhead. Experiments in~\cite{full-DoH} report $\approx$0.2\,s overhead per authoritative hop and a 2.4--2.7$\times$ increase in resolution time compared to using DoH for client-to-resolver and Do53 for resolver-to-nameserver communication.

In summary, existing protocols either protect a single hop, authenticate data without encrypting it, or protect the full path at the cost of a TLS session per authoritative hop. SPiDER explores a lighter-weight alternative for the path from the LR to the ANS, based on per-message asymmetric cryptography.

\section{SPiDER -- Secure and Private DNS with Encrypted Resolution}
\label{sec:Methodology}
\begin{figure}[b!]
    \centering
    \includegraphics[scale=0.25]{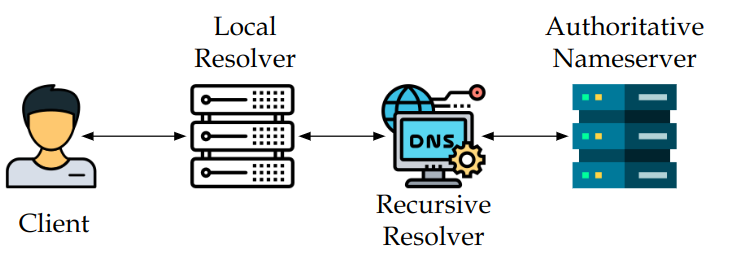}
    \caption{SPiDER Framework}
    \label{fig:Block_Diagram_of_Our_Proposed_Approach}
\end{figure}

In this section, we present our proposed protocol, ``SPiDER -- Secure and Private DNS with Encrypted Resolution'', which provides hop-by-hop encryption and authentication along the DNS resolution path, from the LR through the RR and ANS. SPiDER incorporates a double-layer asymmetric cryptography mechanism to ensure confidentiality, integrity, and authentication across all participating DNS entities beyond the LR boundary. Figure~\ref{fig:Block_Diagram_of_Our_Proposed_Approach} illustrates our system architecture.

\begin{figure*}[htbp]
    \centering
    \includegraphics[scale = 0.21]{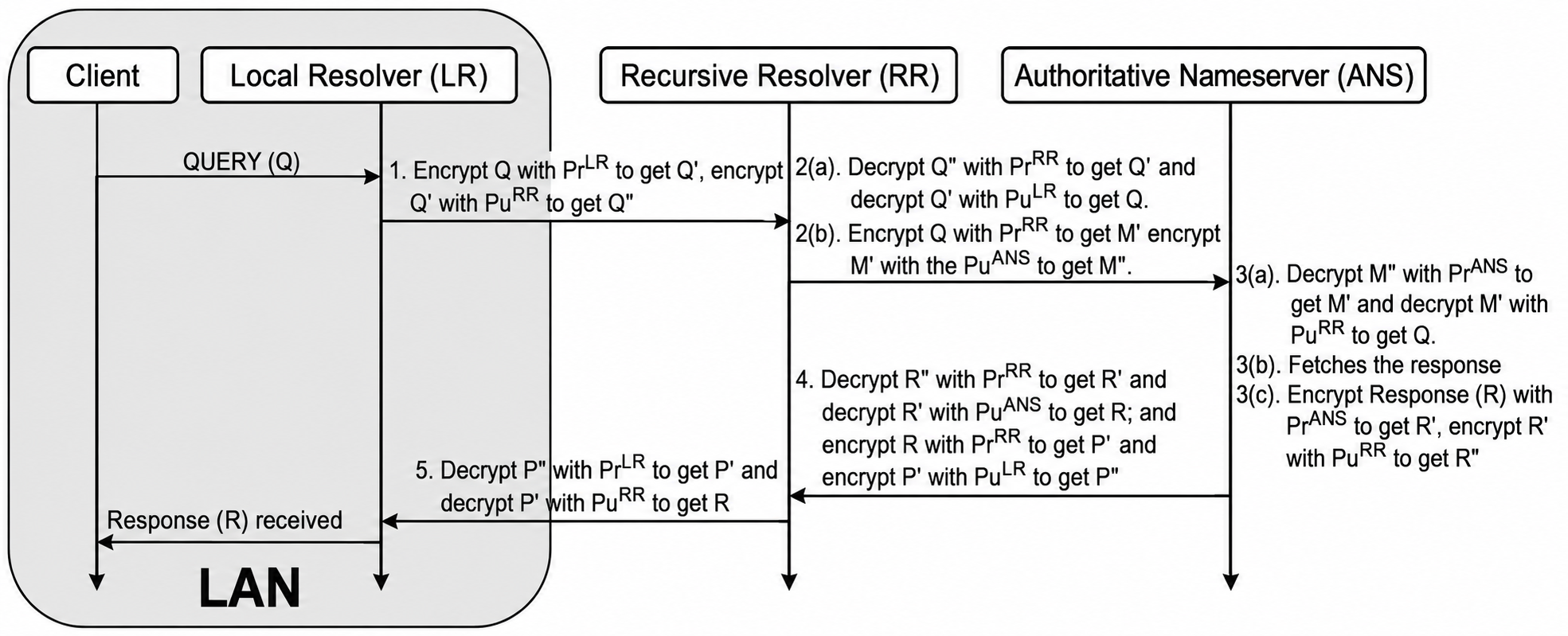}
    \caption{SPiDER Protocol Timing Diagram}
    \label{fig:td}
\end{figure*}

In our design, the communication between the client and the LR is assumed to occur within a trusted organizational network boundary. Although this traffic may traverse intermediate switches or routers, these components operate under the same administrative domain and are not considered adversarial entities. This assumption is consistent with standard enterprise network security guidance: NIST~SP~800-41~Revision~1~\cite{NIST_800_41r1} recommends defense-in-depth through internal segmentation, policy-based access control, and layered firewalls to limit exposure to internal and external threats (\S3.3, \S4, and \S5.1 of~\cite{NIST_800_41r1}). SPiDER establishes its encryption boundary at the LR, where the first layer of public-private key management happens. The RR decrypts and re-encrypts each message and therefore observes the plaintext query; SPiDER protects every network link from the LR to the ANS against on-path eavesdropping and tampering.

\begin{table}[t]
    \centering
    \caption{Notation used in the Figure~\ref{fig:td}}
    \label{table:notation}
    \footnotesize
    \begin{tabular}{ll}
    \toprule
    \textbf{Notation} & \textbf{Description} \\
    \midrule
    $Q$                        & Query \\
    $R$                        & Response \\
    $Pr^{LR}$                  & Private key of local resolver \\
    $Pr^{RR}$                  & Private key of recursive resolver \\
    $Pr^{ANS}$                 & Private key of authoritative nameserver \\
    $Pu^{LR}$                  & Public key of local resolver \\
    $Pu^{RR}$                  & Public key of recursive resolver \\
    $Pu^{ANS}$                 & Public key of authoritative nameserver \\
    \bottomrule
    \end{tabular}
\end{table}
Our design choice allows organizations to adopt SPiDER without modifying client systems while still protecting every hop of the external resolution path: from the LR to the RR and subsequently to the ANS. Each of these three entities generates a public-private key pair, and the public keys are pre-distributed among them. The root and the TLD nameservers are excluded from our SPiDER protocol because their configurations are globally fixed and cannot be changed. Conversely, a custom ANS can be implemented to support the required changes.

Table~\ref{table:notation} provides the notations used for DNS resolution in the SPiDER protocol. Figure~\ref{fig:td} illustrates the DNS query resolution process in the SPiDER protocol, which is elaborated as follows:
\begin{enumerate}[label=\arabic*)]
    \item \textit{Client Initiates DNS Query}: The DNS query is forwarded to the LR, which undergoes two layers of asymmetric encryption: (i) \textit{Authentication Layer}: The query is first signed using the LR's private key; (ii) \textit{Confidentiality Layer}: The signed message is then encrypted using the RR's public key. The resulting doubly encrypted query is securely transmitted to the RR.

    \item \textit{Recursive Resolver -- Decryption and Query Handling}
        \begin{enumerate}[label=(\alph*)]
        \item The RR performs layered decryption and verification to recover the plaintext DNS query.
        \item Then, the RR determines whether the query is SPiDER-compliant or agnostic by matching the query name against its configured list of SPiDER-enabled zones (in our prototype, \texttt{roydns.xyz}):
            \begin{enumerate}[label=(\roman*)]
                \item For SPiDER-agnostic queries, the RR queries follow the standard DNS resolution process.
                \item For SPiDER-compliant queries, the RR applies the same layered encryption process (signing and encryption using ANS keys) and forwards the request to the ANS for resolution.
            \end{enumerate}
    \end{enumerate}
    
    \item \textit{SPiDER-compliant Authoritative Nameserver -- Decryption and Response Generation}
        \begin{enumerate}[label=(\alph*)]
            \item The ANS similarly performs layered decryption to retrieve the query and resolve it to get the corresponding IP address from its zone data.
            \item The response is then protected using the same two-layer process and sent back to the RR as shown in Figure~\ref{fig:td}.
            \item This doubly encrypted response is transmitted back to the RR.
        \end{enumerate}

    \item \textit{Recursive Resolver -- Response Decryption and Forwarding}: The RR applies the corresponding decryption and re-encryption steps before forwarding the response to the LR.
    
    \item \textit{LR -- Final Decryption and Delivery to Client}:
    The LR decrypts the received encrypted response, verifies its authenticity using the RR's public key, and finally delivers the resolved IP address to the client, thereby completing the secure DNS resolution process while considering confidentiality, authentication, and integrity throughout.
\end{enumerate}

Before execution, public keys must be distributed among all entities. In SPiDER, each entity generates a public-private key pair locally and the public keys are pre-distributed out-of-band; replacing this with an automated, authenticated distribution mechanism (e.g., certificate authority-based) is left as our future work.

\begin{table*}[t]
    \centering
    \scriptsize
    \setlength{\tabcolsep}{2pt}
    \caption{Propagation and Processing Times (ms) for SPiDER-agnostic (plaintext) and SPiDER (encrypted) architectures}
    \label{tab: propagation and processing time}
    
    \resizebox{\textwidth}{!}{
    \begin{tabular}{l|ccc|ccc|cc||ccccc|ccccccc|cccc}
    \toprule
    
    \multirow{4}{*}{\textbf{Domain}} 
    
    & \multicolumn{8}{c||}{\textbf{Non-SPiDER (Plaintext)}} 
    & \multicolumn{14}{c}{\textbf{SPiDER (Encrypted)}} \\
    
    \cmidrule(lr){2-9} \cmidrule(lr){10-25}
    
    & \multicolumn{1}{c|}{C$\leftrightarrow$LR} 
    & \multicolumn{2}{c|}{LR} 
    & \multicolumn{1}{c|}{LR$\leftrightarrow$RR}
    & \multicolumn{2}{c|}{RR}
    & \multicolumn{1}{c|}{RR$\leftrightarrow$ANS}
    & \multicolumn{1}{c||}{ANS}
    
    & \multicolumn{1}{c|}{C$\leftrightarrow$LR}
    & \multicolumn{4}{c|}{LR} 
    & \multicolumn{1}{c|}{LR$\leftrightarrow$RR}
    & \multicolumn{6}{c|}{RR} 
    & \multicolumn{1}{c|}{RR$\leftrightarrow$ANS}
    & \multicolumn{3}{c}{ANS} \\
    
    \cmidrule(lr){3-4} \cmidrule(lr){6-7} \cmidrule(lr){9-9}
    \cmidrule(lr){11-14} \cmidrule(lr){16-21} \cmidrule(lr){23-25}
    \cmidrule(lr){2-2}   
    \cmidrule(lr){3-4}   
    \cmidrule(lr){5-5}   
    \cmidrule(lr){6-7}   
    \cmidrule(lr){8-8}   
    \cmidrule(lr){9-9}   
    \cmidrule(lr){10-10}   
    \cmidrule(lr){11-14}   
    \cmidrule(lr){15-15}   
    \cmidrule(lr){22-22} 
    & Prop & Q & R 
    & Prop & Q & R 
    & Prop & Proc
    
    & Prop & Enc & Ov$_E$ & Dec & Ov$_D$
    & Prop & Enc & Dec & Ov & Enc & Dec & Ov
    & Prop & Enc & Dec & Ov \\
    
    \midrule
    
    \texttt{google.com}    
    & 0.89 & 0.16 & 0.06 & 2.11 & 1.55 & 0.08 & -- & -- 
    & 0.99 & 2.45 & 0.07 & 3.34 & 0.06 
    & 2.32 & 7.89 & -- & 1.33 & 3.05 & -- & 0.05
    & -- & -- & -- & -- \\
    
    \texttt{youtube.com}   
    & 0.90 & 0.16 & 0.05 & 2.09 & 0.59 & 0.08 & -- & -- 
    & 0.99 & 2.43 & 0.06 & 3.38 & 0.05 
    & 2.28 & 7.52 & -- & 0.58 & 3.18 &  -- & 0.05
    & -- & -- & -- & --\\
    
    \texttt{cloudflare.com}    
    & 0.90 & 0.16 & 0.05 & 2.08 & 0.59 & 0.08 & -- & -- 
    & 1.01 & 2.43 & 0.07 & 3.36 & 0.04 
    & 2.34 & 8.14 & -- & 0.63 & 3.00 &  -- & 0.06
    & -- & -- & -- & --\\
    
    \texttt{spotify.com}    
    & 0.89 & 0.15 & 0.05 & 2.05 & 0.59 & 0.08 & -- & -- 
    & 1.01 & 2.44 & 0.07 & 3.32 & 0.05 
    & 2.29 & 8.31 & -- & 0.59 & 3.15 &  -- & 0.06
    & -- & -- & -- & --\\
    
    \texttt{telegram.com}    
    & 0.87 & 0.15 & 0.05 & 2.03 & 0.58 & 0.07 & -- & -- 
    & 1.01 & 2.45 & 0.07 & 3.25 & 0.05 
    & 2.32 & 7.69 & -- & 0.60 & 2.94 &  -- & 0.06
    & -- & -- & -- & --\\
    
    \texttt{iitdh.ac.in}    
    & 0.91 & 0.16 & 0.05 & 2.05 & 0.60 & 0.08 & -- & -- 
    & 1.00 & 2.44 & 0.07 & 3.37 & 0.05 
    & 2.34 & 8.00 & -- & 0.61 & 2.91 &  -- & 0.05
    & -- & -- & -- & --\\
    
    \texttt{zomato.com}    
    & 0.94 & 0.16 & 0.06 & 2.11 & 0.60 & 0.08 & -- & -- 
    & 1.01 & 2.45 & 0.07 & 3.39 & 0.05 
    & 2.30 & 7.37 & -- & 0.59 & 2.94 & -- & 0.06
    & -- & -- & -- & --\\
    
    \texttt{chatgpt.com}    
    & 0.95 & 0.15 & 0.06 & 2.18 & 0.63 & 0.08 & -- & -- 
    & 1.01 & 2.46 & 0.06 & 3.40 & 0.05 
    & 2.34 & 7.92 & -- & 0.59 & 2.94 & -- & 0.06
    & -- & -- & -- & --\\
    
    \texttt{yahoo.com}    
    & 0.94 & 0.16 & 0.05 & 2.06 & 0.59 & 0.08 & -- & -- 
    & 1.02 & 2.54 & 0.06 & 4.72 & 0.05 
    & 2.37 & 8.45 & -- & 0.61 & 3.12 & -- & 0.06
    & -- & -- & -- & -- \\
    
    \texttt{gmail.com}    
    & 0.95 & 0.16 & 0.05 & 2.18 & 0.60 & 0.08 & -- & -- 
    & 0.99 & 2.43 & 0.07 & 3.34 & 0.05 
    & 2.31 & 8.44 & -- & 0.57 & 3.15 & -- & 0.06
    & -- & -- & -- & -- \\
    
    \textbf{\texttt{roydns.xyz}}    
    & \textbf{0.90} & \textbf{0.16} & \textbf{0.05} 
    & \textbf{2.08} & \textbf{0.59} & \textbf{0.08} 
    & \textbf{98.27} & \textbf{1.11}
    
    & \textbf{1.01} & \textbf{2.43} & \textbf{0.06} & \textbf{3.82} & \textbf{0.05}
    & \textbf{2.28} & \textbf{8.12} & \textbf{3.17} & \textbf{67.14} & \textbf{2.39} & \textbf{4.87} & \textbf{0.06}
    & \textbf{128.09} & \textbf{1.83} & \textbf{2.64} & \textbf{1.56} \\
    
    \bottomrule
    \end{tabular}
    }
\end{table*}

\section{Resolution Architecture and Deployment Strategy}
\label{sec:Resolution_Architecture_and_System_Configuration}
SPiDER framework is designed for practical deployment on real DNS infrastructures with minimal deviation from standard DNS operations. This section presents the architectural organization, the tools required for the setup, and the configuration details needed to reproduce SPiDER's setup.  
\subsection{Component Overview and Design Choices}
\begin{figure}[t!]
    \centering
    \includegraphics[width=1.0\linewidth]{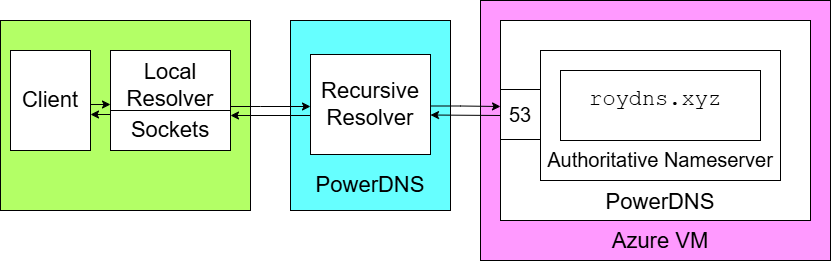}
    \caption{Overview of the experimental environment}
    \label{fig:component}
\end{figure}

SPiDER adheres to the canonical DNS hierarchy as shown in Figure~\ref{fig:component} but extends its middle layers with cryptographic functionality (see Figure~\ref{fig:Block_Diagram_of_Our_Proposed_Approach}).

\textit{Client} generates standard DNS queries using a Python DNS client script, although it can be extended to other DNS applications as well. Since SPiDER introduces its encryption layer after the client, no additional client-side modification or software installation is required.

\textit{LR} serves as the cryptographic entry point of SPiDER. This design allows the resolver to integrate SPiDER's two-layer asymmetric encryption without altering client applications or interfering with DNS transport behavior.

\textit{RR and ANS} are implemented using PowerDNS\footnote{\label{fn:powerdns}PowerDNS: \url{https://www.powerdns.com/powerdns-recursor}}, selected for its modular architecture and compatibility between recursive and authoritative components. The SPiDER cryptographic and routing logic runs as a Python middleware in front of the unmodified PowerDNS Recursor and Authoritative server, which it reaches over the loopback interface on UDP port~53. This keeps the encryption layer at the application level without reengineering DNS internals.

\textit{Transport}: The client reaches the LR using standard Do53 over UDP port~53. SPiDER messages on the LR$\leftrightarrow$RR and RR$\leftrightarrow$ANS hops are carried over TCP, each framed with a length prefix, and a new TCP connection is opened per query. We use TCP because the 516~byte ciphertext exceeds the classic 512~byte UDP DNS message limit; QUIC is a natural alternative that we leave for the future work.

For comparison, we evaluate SPiDER against DoT and DoH under adaptive resolver selection using DNSCrypt-proxy\footnote{\label{fn:proxy}DNSCrypt-proxy: \url{https://github.com/DNSCrypt/dnscrypt-proxy}}.

\subsection{Key Management and Encryption Integration}
SPiDER uses 2048-bit asymmetric RSA key pairs at each of the three cryptographic entities: the LR, the RR, and the ANS. Each middleware component enforces a two-layer asymmetric cryptographic model: (i) the inner layer (authentication) signs packets with the sender's private key using RSA-PSS~\cite[\S8.1]{rfc3447} with SHA-256 and MGF1-SHA-256; and (ii) the outer layer (confidentiality) encrypts the signed payload with receiver's public key using RSA-OAEP~\cite[\S7.1]{rfc3447} with SHA-256 and MGF1-SHA-256, with chunking support for large DNS payloads.

\section{Performance Evaluation}
\label{sec:Performance_Evaluation}
This section presents a comprehensive performance analysis of the SPiDER protocol. Its efficiency is evaluated and compared against existing DNS protocols across multiple parameters, including \textit{packet size}, \textit{RTT}, and other metrics.

For performance evaluation, two domain categories are considered -- ten SPiDER-agnostic domains (as listed in the first 10 rows in column 1 of Table~\ref{tab: propagation and processing time}), and one SPiDER-compliant domain (\texttt{roydns.xyz}). We set up our own ANS so that SPiDER keys could be deployed at the ANS. During the experiments, \texttt{roydns.xyz} was registered via Namecheap and served by our ANS on a Microsoft Azure VM. Each domain is queried 50 times; the client's stub-resolver cache is flushed before every run, and the RR cache is wiped at the start of each experiment. The same architecture is used for the plaintext DNS (Do53) resolution, i.e., SPiDER-agnostic architecture. To compare performance under identical conditions, traffic from both SPiDER-compliant and SPiDER-agnostic architectures is analyzed.

\subsection{Timing Analysis}
\begin{table*}[t]
    \caption{Packet sizes and processing stages across entities and target domains}
    \label{tab:packet-sizes-final}
    \centering
    \resizebox{0.98\textwidth}{!}{
        \begin{tabular}{l *{14}{c}}
        \toprule
        \multirow{10}{*}{\textbf{Domain}}
          & \multicolumn{3}{c}{\textbf{Client}}
          & \multicolumn{5}{c}{\textbf{Local Resolver}}
          & \multicolumn{3}{c}{\textbf{Recursive Resolver}}
          & \multicolumn{3}{c}{\textbf{Authoritative Nameserver}} \\
        \cmidrule(lr){2-4} \cmidrule(lr){5-9} \cmidrule(lr){10-12} \cmidrule(lr){13-15}
          ~
          & \rotatebox{90}{\makecell[l]{Query Packet\\Size (bytes)}}
          & \rotatebox{90}{\makecell[l]{Original Packet\\(before encryption)}}
          & \rotatebox{90}{\makecell[l]{Response Packet\\Size (plaintext)}}
          & \rotatebox{90}{\makecell[l]{Signature Size\\(bytes)}}
          & \rotatebox{90}{\makecell[l]{Delimiter\\(bytes)}}
          & \rotatebox{90}{\makecell[l]{Total Signed\\Data (bytes)}}
          & \rotatebox{90}{\makecell[l]{Chunking\\(Range 1)}}
          & \rotatebox{90}{\makecell[l]{Chunking\\(Range 2)}}
          & \rotatebox{90}{\makecell[l]{After OAEP\\Decryption (bytes)}}
          & \rotatebox{90}{\makecell[l]{After Signature\\Verification (bytes)}}
          & \rotatebox{90}{\makecell[l]{Re-encrypted Packet\\Sent (bytes)}}
          & \rotatebox{90}{Received}
          & \rotatebox{90}{\makecell[l]{Internal\\Processing}}
          & \rotatebox{90}{\makecell[l]{Response\\(IP) (bytes)}} \\
        \midrule
        \texttt{google.com} & 28 & 28 & 44 & 256 & 15 & 299 & 0--189 & 190--298 & 299 & 28 & 516 & -- & -- & -- \\
        \texttt{youtube.com} & 29 & 29 & 56 & 256 & 15 & 300 & 0--189 & 190--299 & 300 & 29 & 516 & -- & -- & -- \\
        \texttt{cloudflare.com} & 32 & 32 & 64 & 256 & 15 & 303 & 0--189 & 190--302 & 303 & 32 & 516 & -- & -- & -- \\
        \texttt{spotify.com} & 29 & 29 & 56 & 256 & 15 & 300 & 0--189 & 190--299 & 300 & 29 & 516 & -- & -- & -- \\
        \texttt{telegram.com} & 30 & 30 & 57 & 256 & 15 & 301 & 0--189 & 190--300 & 301 & 30 & 516 & -- & -- & -- \\
        \texttt{iitdh.ac.in} & 29 & 29 & 88 & 256 & 15 & 300 & 0--189 & 190--299 & 300 & 29 & 516 & -- & -- & -- \\
        \texttt{zomato.com} & 28 & 28 & 71 & 256 & 15 & 299 & 0--189 & 190--298 & 299 & 28 & 516 & -- & -- & -- \\
        \texttt{chatgpt.com} & 29 & 29 & 72 & 256 & 15 & 300 & 0--189 & 190--299 & 300 & 29 & 516 & -- & -- & -- \\
        \texttt{yahoo.com} & 27 & 27 & 134 & 256 & 15 & 298 & 0--189 & 190--297 & 298 & 27 & 516 & -- & -- & -- \\
        \texttt{gmail.com} & 27 & 27 & 43 & 256 & 15 & 298 & 0--189 & 190--297 & 298 & 27 & 516 & -- & -- & -- \\
        \texttt{\textbf{roydns.xyz}} & \textbf{28} & \textbf{28} & \textbf{44} & \textbf{256} & \textbf{15} & \textbf{299} & \textbf{0--189} & \textbf{190--298} & \textbf{299} & \textbf{28} & \textbf{516} & \textbf{516} & \textbf{Yes} & \textbf{44} \\
        \bottomrule
        \end{tabular}
    }
\end{table*}

\begin{table}[t]
    \centering
    \caption{Comparison of DoH, DoT, and SPiDER in terms of RTT (ms)}
    \label{table: all_protocols}
    \begin{tabular}{lccc}
        \toprule
        \textbf{Domain category} & \textbf{DoH} & \textbf{DoT} & \textbf{SPiDER} \\
        \midrule
        SPiDER-agnostic  & 82.15 & 46.60 & 53.33 \\
        SPiDER-compliant & 99.34 & 67.55 & 181.60 \\
        \bottomrule
    \end{tabular}
\end{table}

To examine the timing behavior introduced by SPiDER's encryption layer, propagation time, processing time, and encryption-decryption time were measured separately for each DNS component along the resolution path. Table~\ref{tab: propagation and processing time} presents the detailed breakdown of propagation time, processing time, and encryption/decryption time across each entity for SPiDER-agnostic and SPiDER-compliant architectures, respectively. A noticeable increase occurs between the RR and the ANS, where the SPiDER-compliant architecture requires $\sim$128.09~ms and the SPiDER-agnostic architecture requires $\sim$98.27~ms in comparison to the link between LR and RR. This significant difference observed when comparing the RR$\leftrightarrow$ANS with Client$\leftrightarrow$LR or LR$\leftrightarrow$RR is primarily due to the SPiDER-compliant domain (\texttt{roydns.xyz}), whose ANS is hosted on a global Azure infrastructure, thereby introducing additional propagation time from cross-regional routing.

While the LR and ANS show low and comparable processing times, the RR incurs significantly higher overhead due to two-layer encryption and RSA-based packet chunking. The distinction between encrypted and non-encrypted operations is also evident; for instance, the LR requires $\sim$2.52~ms of processing time under encryption, compared to only $\sim$0.16~ms in the non-encrypted case.

It further summarizes the encryption and decryption times across all entities. The results highlight RSA's computational asymmetry: at the LR, encryption time remains nearly constant (2.43--2.54~ms), whereas decryption time is consistently higher, ranging from 3.25--4.72~ms; the same holds at the RR and the ANS, where decryption also exceeds encryption. This asymmetry results from the number of RSA private-key operations in each phase: the encryption phase performs one RSA-PSS signature and two OAEP encryptions, whereas the decryption phase performs two OAEP decryptions and one signature verification. Since RSA private-key operations dominate the cost, the two private-key decryptions take longer than the single private-key signature. \\ \indent
Overall, the added latency (from global hops and decryption) remains within practical limits, offering hop-by-hop security with acceptable performance trade-offs.

\subsection{Packet Size Evolution}
\label{sec: packet}
Table~\ref{tab:packet-sizes-final} presents the packet size evolution observed across the DNS resolution path. The process begins with a plaintext DNS query, which the LR signs using RSA-PSS, producing a 256~byte signature. The query and signature are concatenated with a 15~byte delimiter, yielding the signed payload (e.g., 28+15+256=299~bytes for \texttt{google.com}), which is then encrypted using RSA-2048 with OAEP padding. With SHA-256, OAEP has 66~bytes of overhead; given the 256~byte RSA modulus, the effective payload capacity per encryption block is limited to 190~bytes.\\ \indent
Signed payloads exceeding this limit are segmented into multiple chunks, each encrypted separately and prefixed with a 2~byte length field for reconstruction during decryption. For instance, two chunks produce a total encrypted size of 516~bytes (256+256+2+2). This chunking ensures compliance with RSA block-size constraints while maintaining confidentiality.\\ \indent
In this framework, the ANS handles only SPiDER-compliant domains (\texttt{roydns.xyz}), while SPiDER-agnostic domains follow standard DNS without encryption. The response phase mirrors the query process, with decryption, processing, and re-encryption at each entity using the same chunking logic, ensuring consistent packet formatting. \\ \indent
Overall, the ANS decrypts the received 516~byte encrypted payload, resolves the DNS query, and re-encrypts the 44~byte response for secure return to the RR. Table~\ref{tab:packet-sizes-final} summarizes query size, encryption overhead, chunking range, and response size across all entities, confirming that despite encryption-induced size increases, all packets remain within TCP limits, ensuring efficient SPiDER-compliant communication.

\subsection{Comparative Analysis}
\label{sec:Performance}
Table~\ref{table: all_protocols} summarizes the comparative evaluation of DoH~\cite{DoH_RFC}, DoT~\cite{DoT_RFC}, and our proposed SPiDER protocol based on RTT.

For RTT performance, DoT achieves the lowest RTT values across both domain categories, while SPiDER records 53.33~ms for SPiDER-agnostic domains and 181.60~ms for SPiDER-compliant domains. For SPiDER-agnostic domains, DoH records the highest RTT (82.15~ms). Despite its additional encryption layers, SPiDER outperforms DoH by more than 25~ms for SPiDER-agnostic domains, while being only 6--114~ms slower than DoT. DoH latency ranges from 80 to 95 ms for most domains but shows high variability (standard deviation $>50$ ms), driven by dynamic resolver selection and network conditions in \texttt{dnscrypt-proxy}.

Although DoT remains the fastest protocol, SPiDER, unlike DoT and DoH, also protects the RR$\leftrightarrow$ANS hop, without the per-hop TLS sessions required in Full-DoH. This combination of moderate RTT and protection of every hop from the LR to the ANS makes SPiDER a practical alternative for organizations that operate their own LR.

\section{Conclusion and Future Scope}
\label{sec:Conclusion}
In this paper, we proposed SPiDER, a hop-by-hop encrypted DNS resolution protocol that uses a two-layer asymmetric cryptographic model. It ensures confidentiality, integrity, and authentication on every hop from the LR to the ANS. The experimental results show that DNS resolution times, i.e., from client to RR, remain close to traditional DNS, while global hops (between the RR and the ANS) incur additional latency due to encryption overhead and propagation delay. Decryption consistently takes longer than encryption, reflecting the computational cost of RSA exponentiation, with the RR identified as the most resource-intensive component. For SPiDER-agnostic domains, SPiDER's RTT remains between that of DoT and DoH. The chunking mechanism effectively accommodates RSA block-size limits, yielding a fixed 516~byte ciphertext for typical queries and responses.

As part of our future work, we plan to extend SPiDER to support encrypted zone transfers and secondary authoritative replication, enabling the deployment of multi-ANSs to maintain secure synchronization.

\section*{Acknowledgement}
This work was supported by the Anusandhan National Research Foundation, Department of Science and Technology, Government of India, under Grant CRG/2023/008669.

\balance
\bibliographystyle{IEEEtran}
\bibliography{references}

\end{document}